\documentclass{iopjournal}

\RequirePackage{float}

\usepackage{amsmath,amssymb,booktabs}
\usepackage[T1]{fontenc}
\usepackage{lmodern}
\hypersetup{hidelinks,pdfauthor={De-Zhang Li, Tong-Yu Lin, Xin Wang, Guang-Ming Zhang},pdftitle={Transfer matrix study of the comparison between the residual entropies of cubic ice and hexagonal ice}}
\renewcommand{\articletype}[1]{\noindent{\scriptsize\sffamily\bfseries\MakeUppercase{#1}}\par\vspace{2mm}}
\newcommand{\Tr}{\mathop{\rm Tr}\nolimits}
\newcommand{\Ic}{{\rm Ic}}
\newcommand{\Ih}{{\rm Ih}}
\newcommand{\stackseq}[1]{\mbox{``$#1$''}}
\newcommand{\one}{{\boldsymbol 1}}
\newcommand{\lM}{\lambda_{{\rm max},M}}
\newcommand{\lA}{\lambda_{{\rm max},MA}}
\newcommand{\fig}[3][1]{\begin{figure}[htbp]\centering\includegraphics[width=#1\linewidth]{#2.pdf}\caption{#3}\label{fig:#2}\end{figure}}

\begin{document}

\articletype{Paper} 

\title{Transfer matrix study of the comparison between the residual entropies of cubic ice and hexagonal ice}

\author{De-Zhang Li$^{1}$\orcid{0000-0001-8039-449X}, Tong-Yu Lin$^{2}$\orcid{0009-0002-7643-4991} and Xin Wang$^{3,4,\dag}$\orcid{0000-0003-2971-5088}}

\affil{$^1$Quantum Science Center of Guangdong-Hong Kong-Macao Greater Bay Area, Shenzhen 518045, China}

\affil{$^2$Department of Physics, Tsinghua University, Beijing 100084, China}

\affil{$^3$Department of Physics, City University of Hong Kong, Hong Kong SAR, China}

\affil{$^4$City University of Hong Kong Shenzhen Research Institute, Shenzhen 518057, China}


\affil{$^\dag$Author to whom any correspondence should be addressed.}

\email{x.wang@cityu.edu.hk}


\begin{abstract}
Cubic ice (ice Ic) and hexagonal ice (ice Ih) differ in the stacking of identical hexagonal monolayers. We study how the stacking sequence affects the residual entropy. Let $M$ be the transfer matrix of a monolayer of ice Ic. A permutation $A$ of the vertical bonds gives $M^{T}=AMA$, so that $MA$ is a symmetric transfer matrix for a monolayer of ice Ih. We show that cubic stacking minimizes the residual entropy among the ice-I polytypes considered. The largest eigenvalues of $M$ and $MA$ are equal if and only if a nonnegative leading eigenvector of $M$ is invariant under the permutation $A$. For periodic monolayers consisting of $2n^2$ oxygen sites, we obtain $\lM=\lA$ for $n=1,2$ and $\lM<\lA$ for $n=3,4,5$. We relate the entropy difference to two eigenvector overlaps whose scaling with layer size determines whether the difference persists in the thermodynamic limit.
\end{abstract}

\section{Introduction}   \label{intro}
In ordinary ice, each oxygen has four nearest neighbors~\cite{RN242,RN91}. The oxygen atoms occupy well-defined lattice sites, whereas the hydrogen positions are subject to the ice rules~\cite{RN41}. There is one hydrogen between each pair of neighboring oxygens. Of the four hydrogens surrounding an oxygen, two lie close to it and form an $\mathrm{H_2O}$ molecule with it. A single oxygen lattice thus admits many arrangements of the hydrogens. This degeneracy accounts for the discrepancy between the calorimetric and spectroscopic entropies of water noted by Giauque and Ashley in 1933~\cite{RN43}. Wollan \textit{et al.} subsequently studied the hydrogen distribution in ice by neutron diffraction~\cite{RN238}.

Let $W$ denote the number of hydrogen bond configurations that satisfy the ice rules. A system of $N_{\rm H_2O}$ water molecules has $2N_{\rm H_2O}$ bonds, with two possible positions for the hydrogen on each bond. Six of the $2^4$ arrangements around an oxygen satisfy the ice rules. In 1935, Pauling~\cite{RN42} treated the constraints at different oxygens as independent and obtained
\begin{equation}
 W\simeq 2^{2N_{\rm H_2O}}\left(\frac{6}{16}\right)^{N_{\rm H_2O}}
 =\left(\frac32\right)^{N_{\rm H_2O}}. \label{eq:Pauling}
\end{equation}
The corresponding molar entropy $R\ln(3/2)$ is about $0.806\ {\rm cal\,mol^{-1}\,K^{-1}}$, in good agreement with the value $0.82\pm0.05\ {\rm cal\,mol^{-1}\,K^{-1}}$ obtained by Giauque and Stout~\cite{RN47}. Taking the Boltzmann constant $k_{\rm B}$ to be unity, we write the residual entropy per water molecule as
\begin{equation}
 S=\lim_{N_{\rm H_2O}\to\infty}\frac{1}{N_{\rm H_2O}}\ln W=\ln w .
 \label{eq:S}
\end{equation}
We assign equal weight to all allowed hydrogen configurations and count them for a prescribed stacking sequence.

Pauling's approximation gives the same $w$ for all four-coordinated ice lattices. Along a closed path, however, the ice rules at different oxygen sites are correlated. The number of such paths of a given length depends on the lattice. Takahasi~\cite{RN235} made an early correction to Pauling's approximation. Onsager and Dupuis~\cite{RN44} showed that $3/2$ is a lower bound for $w$. DiMarzio and Stillinger~\cite{RN48} introduced a matrix method for square ice and three-dimensional ice. Nagle~\cite{RN169,RN46,RN108} developed a series expansion for these systems. Extrapolating the first five terms, he obtained the same molar residual entropy, $0.8145\pm0.0002\ {\rm cal\,mol^{-1}\,K^{-1}}$, for cubic ice (ice Ic) and hexagonal ice (ice Ih). Ihm~\cite{RN182} interpreted the residual entropy in terms of fractional exclusion statistics. Lokotosh and Gorun~\cite{RN187} examined the contributions to the entropy of Pauling ice.

In two dimensions, Lieb~\cite{RN40,RN39} solved the transfer matrix of square ice by the Bethe ansatz and obtained $w=(4/3)^{3/2}$. Series expansions for ice on the kagom\'e and ruby lattices were given by Lin and Tang~\cite{RN154} and Lin and Ma~\cite{RN155}, respectively. Kirov~\cite{RN113,RN112} enumerated hydrogen bond configurations in two-dimensional ice models, ice nanotubes and ice layers.

Ice Ic and ice Ih are built from the same hexagonal monolayer. Gohlke \textit{et al.}~\cite{RN110} related the intermediate polarization plateaux of ice Ih to honeycomb and square lattice dimer models. Li \textit{et al.} calculated the residual entropy of a hexagonal monolayer for two different conditions on the vertical bonds connecting successive monolayers~\cite{RN225}. An electric field perpendicular to the layer led to a kagom\'e Ising model, whereas periodic identification of the upper and lower bonds as in ice Ic gave a square lattice six-vertex model.

Neither $w_{\Ic}$ nor $w_{\Ih}$ is known exactly. Berg \textit{et al.}~\cite{RN94,RN95} used multicanonical simulations for ordinary ice. Herrero and Ram\'irez~\cite{RN96,RN97} calculated the configurational entropies of several ice polymorphs by thermodynamic integration. Taking particular care with finite-size corrections, Kolafa~\cite{RN98} obtained
\begin{equation}
 w_{\Ic}=1.5074660(36),\qquad w_{\Ih}=1.5074674(38).
 \label{eq:kolafa}
\end{equation}
These values give $S_{\Ih}-S_{\Ic}\simeq9.3\times10^{-7}$, whereas the uncertainty in either entropy exceeds $2\times10^{-6}$. The difference thus remains unresolved at this precision. Ferreyra and Grigera~\cite{RN102} examined the effects of periodic, antiperiodic and open boundary conditions on square, cubic and hexagonal ice.

Vanderstraeten \textit{et al.}~\cite{RN103} studied the residual entropy of ice Ic by a tensor network method. For ice Ih, Hayashi \textit{et al.}~\cite{RN101} combined Wang--Landau and multicanonical simulations with replica exchange. Li \textit{et al.}~\cite{RN170} incorporated the ice rules of ice Ih into an effective Ising model and obtained $w_{\Ih}=1.507427(23)$ by a Wang--Landau Monte Carlo simulation.

Onsager proved that $w_{\Ih}\geqslant w_{\Ic}$, as described in Nagle's PhD thesis~\cite{RN169} (pp.~15--16, figure~11). In a previous work~\cite{RN850}, this inequality was derived using the transfer matrices $M$ for a monolayer of ice Ic and $MM^{T}$ for a bilayer of ice Ih. At fixed layer size, the two residual entropies are equal precisely when $\lambda_{{\rm max},MM^{T}}=\lM^2$. It was also found that the two row-by-row transfer matrices of a staggered six-vertex model obtained by cutting ice Ih parallel to a prism face share a leading eigenvector. In the present study we relate equality of the two residual entropies for finite layers to the existence of a common leading eigenvector of $M$ and $M^{T}$.

Xu \textit{et al.}~\cite{RN733} studied the two ice systems using tensor networks. A fidelity of about 0.999903 between $MM^{T}$ and $M^{T}M$ in their normalization was found. By optimizing infinite projected entangled pair states and extrapolating in the correlation length, the study obtained $S_{\Ic}=0.4104248(14)$ and $S_{\Ih}=0.4104251(6)$. These results led to a suggestion that the two residual entropies are equal. If $M$ is normal, we would indeed have $\lambda_{{\rm max},MM^{T}}=\lM^2$. The entropy depends only on the largest eigenvalue, however, and a comparison of the bulk entropies requires taking the layer size to infinity.

Chen and Ran~\cite{RN883} extended the comparison to arbitrary periodic sequences of hexagonal monolayers. For an even number of layers of the same size, they applied the Schatten--H\"older inequality to the trace of a product of $M$ and $M^{T}$. They showed that the alternating sequence, corresponding to ice Ih, maximizes the number of allowed configurations. They also obtained $1.503360\leqslant w\leqslant1.540196$ for the polytypes considered and the sharper upper bound $w_{\Ic}\leqslant1.527699$ for ice Ic. In the present study we address the other extreme and show that cubic stacking minimizes the residual entropy.

Matsumoto~\cite{RN890} introduced a twin boundary into ice Ic and considered the monolayer immediately above the boundary. He compared the probability distributions of the configurations of the lower and upper vertical bonds of this monolayer, with the lower vertical bonds crossing the twin boundary. From Monte Carlo calculations in the zero-flux sector for systems containing up to $18\,432$ water molecules, he obtained a combined estimate of $(1.89\pm0.14)\times10^{-6}$ for a lower bound on $w_{\Ih}-w_{\Ic}$. In a second calculation, Matsumoto introduced a factor $t$ for each occupied bond in Nagle's even-subgraph expansion and evaluated the series through order 28. The coefficients of $\ln w$ for the two ice systems agree through order 14. Both calculations suggest a higher residual entropy for ice Ih. Using open tubes for the lower bounds and a weighted row sum for the upper bound, Matsumoto also obtained
\begin{equation}
 1.5045434938\leqslant w_{\Ic}\leqslant w_{\Ih}\leqslant1.5225693461,
 \qquad w_{\Ih}\geqslant1.5045724212 .
 \label{eq:matsu}
\end{equation}
Since the two lower bounds in equation~(\ref{eq:matsu}) refer to $w_{\Ic}$ and $w_{\Ih}$ separately, their difference does not give a lower bound on $w_{\Ih}-w_{\Ic}$.

The remainder of this paper is organized as follows. Section~\ref{trans} describes the two oxygen lattices and the construction of $M$ and $MM^{T}$. In Section~\ref{bond} we derive a monolayer transfer matrix for ice Ih, establish bounds on the residual entropy for general stacking sequences and obtain a necessary and sufficient condition for equality of the two leading eigenvalues. We then identify the blocks in which these eigenvalues occur and reduce the blocks by symmetry. Section~\ref{numer} presents the results for $n=1,\ldots,5$. Section~\ref{discuss} relates the entropy difference to the leading eigenvectors and discusses the thermodynamic limit.

\section{Oxygen lattices and transfer matrices}   \label{trans}
Figure~\ref{fig:crystals} shows the oxygen lattices of ice Ic and ice Ih. We take the $[111]$ direction of the diamond lattice of ice Ic and the $[0001]$ direction of ice Ih as vertical. Removing the vertical bonds separates either lattice into identical hexagonal monolayers. Each monolayer has oxygen sites at two heights. A lower site has three neighbors in the same layer and one in the layer below. An upper site has three neighbors in the same layer and one in the layer above.
\fig{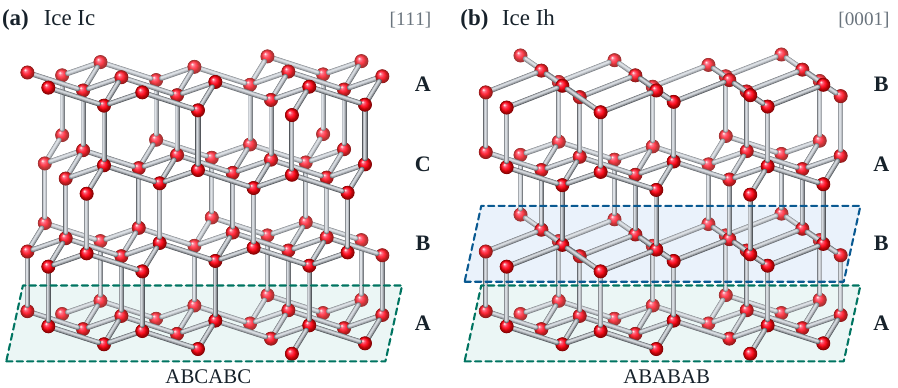}{Oxygen lattices of (a) ice Ic and (b) ice Ih. The red spheres denote oxygen sites. The bonds parallel to $[111]$ in (a) and $[0001]$ in (b) are referred to as vertical bonds. The broken lines enclose a monolayer in (a) and the two successive monolayers of a bilayer in (b). A, B and C specify the lateral positions of the lower sites in successive monolayers.}

Viewed along the vertical bonds, the lower sites form a triangular lattice. The upper sites lie at the centers of one set of alternate triangles. We label the lower and upper positions A and B, respectively, and the remaining triangle centers C. In the next monolayer the lower sites must occupy B, while the upper sites may occupy C or A. Repeating the same lateral shift gives the sequence ABCABC$\cdots$ of ice Ic. Alternating the shift and its reverse gives the sequence ABAB$\cdots$ of ice Ih. Up to a lateral translation, the repeating unit is thus a monolayer for ice Ic and a bilayer for ice Ih.

We consider an $n\times n$ array of primitive cells with periodic boundary conditions in both directions. With $N=n^2$, each monolayer contains $2N$ oxygen sites and $3N$ internal bonds, with $N$ vertical bonds on each face. An arrow points from the donor to the acceptor of a hydrogen bond. The ice rules require two incoming and two outgoing arrows at each site. We number the lower and upper vertical bonds $1,2,\ldots,N$ and $1',2',\ldots,N'$, respectively, as shown in figure~\ref{fig:vertical} for $n=3$. The sites incident on bonds $i$ and $i'$ in this layer are denoted by $U_i$ and $V_i$.

We now construct the transfer matrix $M$ for ice Ic~\cite{RN850}. The configurations of the lower and upper vertical bonds are denoted by $\alpha=(a_1,a_2,\ldots,a_N)$ and $\beta=(b_1,b_2,\ldots,b_N)$, respectively, with 1 for an upward arrow and 0 for a downward arrow. They specify the row and the column of $M$. For given $\alpha$ and $\beta$, the matrix element $M_{\alpha\beta}$ is the number of ways to orient the remaining $3N$ bonds in accordance with the ice rules. We assign to $\alpha$ the row index $1+\sum_{i=1}^N(1-a_i)2^{i-1}$. Thus the first three rows correspond to $(\uparrow,\uparrow,\uparrow,\ldots)$, $(\downarrow,\uparrow,\uparrow,\ldots)$ and $(\uparrow,\downarrow,\uparrow,\ldots)$, respectively. The columns are numbered in the same way.

To write $M_{\alpha\beta}$ explicitly, we number the sites in figure~\ref{fig:vertical}(b) from left to right in each row and the rows from bottom to top. If $i=1+nr+c$, the three $V$ sites joined to $U_i$ are in the cells
\begin{equation}
 (r,c),\qquad (r-1,c),\qquad (r-1,c+1),\qquad 0\leqslant r,c<n .
 \label{eq:neigh}
\end{equation}
Both coordinates are taken modulo $n$. In particular, a bond leaving the bottom row re-enters at the top row with the column specified in equation~(\ref{eq:neigh}). Put $x_e=1$ if the arrow on an internal bond $e$ points from $U$ to $V$, and $x_e=0$ otherwise. We have
\begin{equation}
 M_{\alpha\beta}=\sum_{\{x_e=0,1\}}\prod_{i=1}^{N}
 \delta_{\sum_{e\ni U_i}x_e,\,1+a_i}\,
 \delta_{\sum_{e\ni V_i}x_e,\,1+b_i}.
 \label{eq:M}
\end{equation}
For example, an upward arrow on bond $i$ points into $U_i$, so two of the three internal arrows at $U_i$ must point out. An upward arrow on $i'$ points out of $V_i$, so two internal arrows at $V_i$ must point in. These are the two constraints in equation~(\ref{eq:M}).

Summing each constraint over $i$ gives $\sum_i a_i=\sum_i b_i=k$, since each internal bond is counted once in either sum. Thus $M$ is block diagonal, with
\begin{equation}
 M=\bigoplus_{k=0}^{N}M_k,\qquad {\rm dim}\,M_k=\binom{N}{k}.
 \label{eq:block}
\end{equation}
Reversing all the arrows interchanges $M_k$ and $M_{N-k}$. The same decomposition holds for the transfer matrix $\widetilde M$ of the second monolayer of ice Ih.

The two monolayers of ice Ih are mirror images of one another. We label the vertical bonds above the second layer $1'',2'',\ldots,N''$ in such a way that $i''$ lies directly above $i$. The bonds $1',2',\ldots,N'$ are common to the two layers. Let $\beta$ and $\gamma$ denote the configurations of the primed and double-primed bonds, respectively. If we reflect the second monolayer in the plane bisecting the common bonds, $i''$ goes over to $i$, and the two halves of $i'$ are interchanged. An upward arrow becomes a downward arrow and vice versa. Thus $(\beta,\gamma)$ goes over to $(-\gamma,-\beta)$, the minus sign indicating reversal of every arrow. Since reversing all the arrows leaves the ice rules unchanged, we obtain~\cite{RN850}
\begin{equation}
 \widetilde M_{\beta\gamma}=M_{-\gamma,-\beta}=M_{\gamma\beta},
 \qquad \widetilde M=M^{T}.
 \label{eq:transpose}
\end{equation}
The transfer matrix for a bilayer of ice Ih is therefore $M\widetilde M=MM^{T}$. For $m$ monolayers the numbers of ice-ruled configurations under periodic boundary conditions are
\begin{equation}
 W_{\Ic}(n,m)=\Tr M^m,\qquad
 W_{\Ih}(n,m)=\Tr (MM^{T})^{m/2}.
 \label{eq:W}
\end{equation}
The labels follow the lateral displacements of the layers. Periodic closure is possible for $m$ a multiple of three in ice Ic and for even $m$ in ice Ih. In either case there are $2Nm$ sites. Taking $m\to\infty$ at fixed $n$, we obtain the residual entropies per site
\begin{equation}
 S_{\Ic}(n)=\frac{1}{2n^2}\ln\lM,\qquad
 S_{\Ih}(n)=\frac{1}{4n^2}\ln\lambda_{{\rm max},MM^{T}}.
 \label{eq:finite}
\end{equation}
Section~\ref{central} establishes the properties of the blocks that justify this limit. We obtain the bulk entropies $S_{\Ic}$ and $S_{\Ih}$ by subsequently letting $n\to\infty$.

\section{Permutation of bond indices and symmetry analysis}   \label{bond}
The reflection that gives $\widetilde M=M^{T}$ interchanges the two faces of a monolayer. A half-turn about a vertical axis also superposes the two monolayers of ice Ih, while preserving the upper and lower faces. Comparing the two operations relates $M^{T}$ to $M$ by a permutation of bond indices.

\subsection{The $A$-permutation}   \label{A-p}
Reference~\cite{RN890} relates $M^{T}$ to $M$ by inversion in the basal plane. We describe this operation using the bond indices in figure~\ref{fig:vertical}.

Consider the $3\times3$ system in figure~\ref{fig:vertical}(a). From bottom to top, the three sets of vertical bonds are $1,\ldots,9$, $1',\ldots,9'$ and $1'',\ldots,9''$. The first three green bonds from the left in (a), $1',4',7'$, belong to successive rows in the top view (b). Figure~\ref{fig:vertical}(c) shows the section containing bonds $2$, $2'$ and $2''$. Bond $2'$ is common to the two layers. Thus in
\begin{equation}
 (M\widetilde M)_{\alpha\gamma}
       =\sum_\beta M_{\alpha\beta}\widetilde M_{\beta\gamma}
 \label{eq:joint}
\end{equation}
the second arrow of $\beta$ is read on bond $2'$ in both factors.

Viewed from above, the second monolayer has the bond indices shown in figure~\ref{fig:turn}(a). We rotate it through $180^\circ$ about the vertical line midway between the projections of $5'$ and $5''$ and superpose it on the first monolayer. In figure~\ref{fig:turn}(b), the indices inside the circles are carried along with the second monolayer and those outside the circles refer to the first one.

\fig{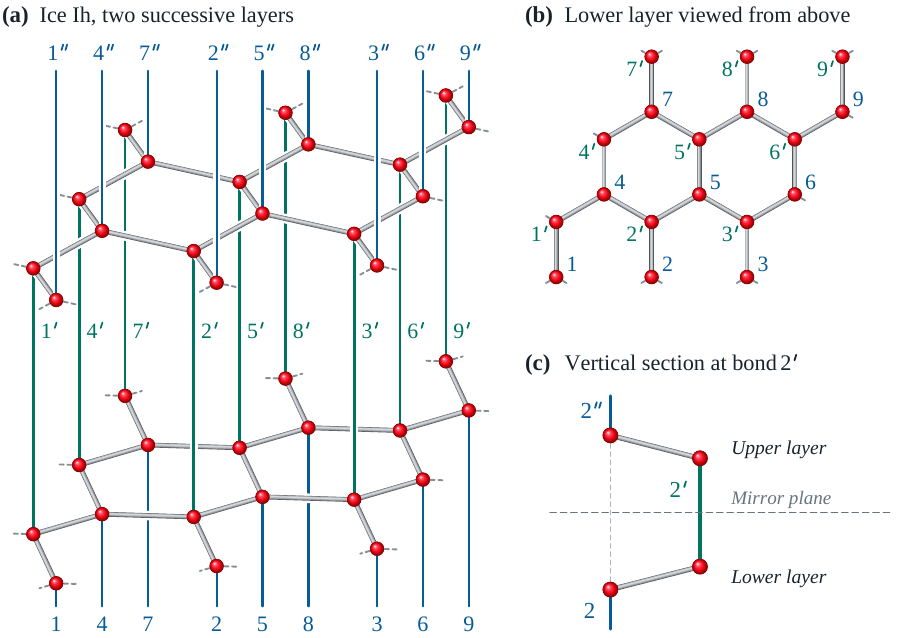}{(a) Two successive monolayers of ice Ih. The nine bonds joining the layers are green. The vertical bonds below and above the bilayer are blue. (b) The lower layer as seen along the vertical bonds. (c) Vertical section through $2$, $2'$ and $2''$. The dashed vertical line indicates the alignment of $2$ and $2''$. The horizontal line gives the plane of reflection in equation~(\ref{eq:transpose}).}

\fig{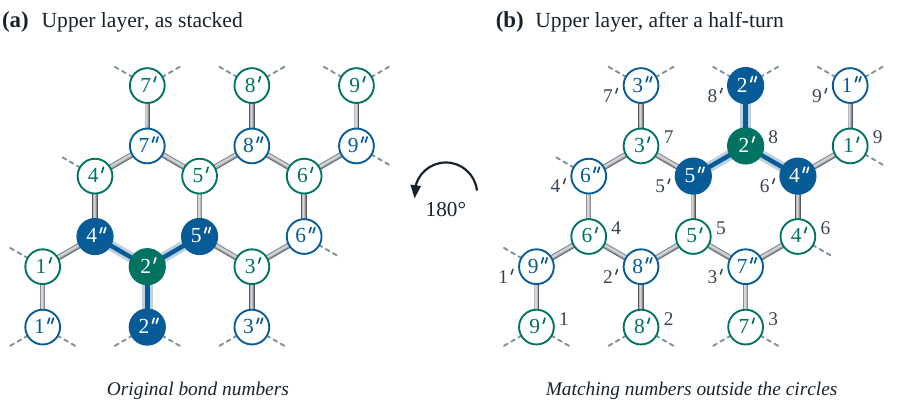}{The upper layer of figure~\ref{fig:vertical}(a) viewed along the vertical bonds (a) before and (b) after a rotation about the vertical axis. Green and blue circles refer to the lower and upper vertical bonds of this layer, respectively. In (b) the numbers outside the circles are those of figure~\ref{fig:vertical}(b). The three heavy lines show how the bonds incident on the oxygen at $2'$ are brought into coincidence with those at $8$.}

For example, the site incident on $2'$ in the upper layer has three neighbors carrying bonds $2''$, $4''$ and $5''$. The rotation takes $2'$ to $8$ and these three bonds to $8'$, $6'$ and $5'$, respectively. These are precisely the bonds attached to the three neighbors of $U_8$ in figure~\ref{fig:vertical}(b). The full correspondence is
\begin{equation}
 \setlength{\arraycolsep}{4.5pt}\begin{array}{l|rrrrrrrrr}
 \text{Lower bonds of the upper layer}&1'&2'&3'&4'&5'&6'&7'&8'&9'\\
 \text{Lower bonds of the lower layer}&9&8&7&6&5&4&3&2&1\\ \hline
 \text{Upper bonds of the upper layer}&1''&2''&3''&4''&5''&6''&7''&8''&9''\\
 \text{Upper bonds of the lower layer}&9'&8'&7'&6'&5'&4'&3'&2'&1'
 \end{array}
 \label{eq:labels}
\end{equation}
An upward arrow on $2'$ thus coincides with an upward arrow on $8$. The rotation permutes the positions of the vertical bonds and preserves the arrow directions.

For an $n\times n$ layer, the half-turn reverses both the order of the rows and the order of the bonds within each row. This holds separately for both faces, including the bonds crossing the periodic boundaries. Denote the resulting permutation of bond configurations by $A$, i.e.
\begin{equation}
 A\alpha=(a_N,a_{N-1},\ldots,a_1),\qquad
 A_{\alpha\beta}=\delta_{\alpha,A\beta},\qquad A^{T}=A,\quad A^2=I .
 \label{eq:A}
\end{equation}
We call this operation the $A$-permutation. It leaves the number $k$ of upward arrows unchanged and acts within each block of equation~(\ref{eq:block}).

Since every arrangement of the internal bonds is carried along in the rotation, $\widetilde M_{\beta\gamma}=M_{A\beta,A\gamma}$. Combining this result with equation~(\ref{eq:transpose}), we obtain
\begin{equation}
 \widetilde M=M^{T}=AMA,\qquad (MA)^{T}=MA,\qquad
 M\widetilde M=MM^{T}=(MA)^2 .
 \label{eq:AMA}
\end{equation}
The inversion in lemma~1 of Reference~\cite{RN890} is centered at the origin of the periodic array. Our half-turn is centered on the cell, so the two permutations differ only by a translation. Equation~(\ref{eq:AMA}) gives a symmetric transfer matrix $MA$ for a single monolayer of ice Ih. We write
\begin{equation}
 r=\lM=\rho(M),\qquad
 \sigma=\lA=\sqrt{\lambda_{{\rm max},MM^{T}}}=\|M\|_2 ,
 \label{eq:rs}
\end{equation}
where $\rho$ denotes the spectral radius. The entropy difference at fixed $n$ is therefore
\begin{equation}
 \Delta_n=S_{\Ih}(n)-S_{\Ic}(n)=\frac{1}{2n^2}\ln\frac{\sigma}{r}\geqslant0.
 \label{eq:gap}
\end{equation}

\subsection{Cubic stacking minimizes the residual entropy of ice-I polytypes}   \label{mini}
Reference~\cite{RN883} represents a periodic stacking by a product of $p$ monolayer transfer matrices. We list these matrices from bottom to top. For example, the sequence \stackseq{M\;M\;M^{T}\;M^{T}} has transfer matrix $M^2(M^{T})^2$. In general, the transfer matrix for one period is
\begin{equation}
 C_p=K_1K_2\cdots K_p,\qquad K_j=M\ \text{or}\ M^{T}.
 \label{eq:product}
\end{equation}
For ice Ic all the factors are $M$, so that $C_p=M^p$. For ice Ih the two orientations alternate and $C_p=(MM^{T})^{p/2}$ for even $p$. We prove that
\begin{equation}
 r^p\leqslant\rho(C_p)\leqslant\sigma^p .
 \label{eq:both}
\end{equation}
Reference~\cite{RN883} uses the Schatten--H\"older inequality to obtain the finite-height bound $\Tr C_p\leqslant\Tr(MM^{T})^{p/2}$ for even $p$. The upper bound on the spectral radius holds for any $p$, since every factor has the same 2-norm,
\[
 \rho(C_p)\leqslant\|K_1\cdots K_p\|_2
 \leqslant\prod_{j=1}^p\|K_j\|_2=\sigma^p .
\]
The lower bound requires a separate argument. For two nonnegative matrices, $\rho(K_1K_2)$ can be either larger or smaller than $\rho(K_1)\rho(K_2)$. Here the two factors available at each step are transposes of one another. We exploit the resulting relation between their left and right eigenvectors.

Consider a block of $M$ in which $r$ is attained and suppress the block index. As shown in Section~\ref{central}, this block is irreducible. Let $v$ be its positive right eigenvector corresponding to $r$. By equation~(\ref{eq:AMA}), $Av$ is a right eigenvector of $M^{T}$ corresponding to $r$. Define
\begin{equation}
 \pi_i=\frac{v_i(Av)_i}{v^{T}Av},\qquad
 G(x)=\prod_i x_i^{\pi_i},\qquad x_i>0 .
 \label{eq:G}
\end{equation}
The index $i$ labels a configuration of the vertical bonds. On replacing $M$ by $M^{T}$, the two vectors $v$ and $Av$ exchange roles. Their componentwise products, and hence the weights $\pi_i$, remain unchanged.

The inequality of Friedland and Karlin~\cite{RN891} takes a particularly simple form in this case. Put $P_{ij}=M_{ij}v_j/(rv_i)$ and $z_j=x_j/v_j$. We have $\sum_j P_{ij}=1$ and $\sum_i\pi_iP_{ij}=\pi_j$. By the concavity of the logarithm,
\begin{equation}
 \begin{split}
 \ln\frac{G(Mx)}{rG(x)}
 &=\sum_i\pi_i\ln\left(\sum_jP_{ij}z_j\right)-\sum_i\pi_i\ln z_i\\
 &\geqslant\sum_{ij}\pi_iP_{ij}\ln z_j-\sum_i\pi_i\ln z_i=0 .
 \end{split}
 \label{eq:FK}
\end{equation}
Replacing $M$ and $v$ by $M^{T}$ and $Av$, respectively, we obtain
\begin{equation}
 G(Mx)\geqslant rG(x),\qquad G(M^{T}x)\geqslant rG(x).
 \label{eq:twoG}
\end{equation}
Successive applications of equation~(\ref{eq:twoG}) give $G(C_px)\geqslant r^pG(x)$. To pass from this result to the spectral radius, repeat the same $p$ layers $q$ times and take $x=\one$, the vector with all its components equal to unity. Then
\begin{equation}
 r^{pq}\leqslant G(C_p^q\one)\leqslant\max_i(C_p^q\one)_i
                 =\|C_p^q\|_\infty .
 \label{eq:Gelfand}
\end{equation}
Taking the $q$th root and letting $q\to\infty$, we obtain $r^p\leqslant\rho(C_p)$ for this block via the Beurling-Gelfand formula. This completes the proof the equation~(\ref{eq:both}).

Each period contains $2Np$ oxygen sites. In the limit of infinitely many periods, equation~(\ref{eq:both}) gives
\begin{equation}
 S_{\Ic}(n)\leqslant S(n\,|\,C_p)=\frac{1}{2Np}\ln\rho(C_p)
               \leqslant S_{\Ih}(n) .
 \label{eq:periodic}
\end{equation}
The lower bound concerns the growth rate with the number of periods. It gives no comparison between $\Tr M^p$ and $\Tr C_p$ for a single period.

For an arbitrary sequence of $p$ layers with both ends free, the number of configurations is $F_p=\one^{T}C_p\one$, where all blocks are now included. Equation~(\ref{eq:Gelfand}) with $q=1$ and the Schwarz inequality give
\begin{equation}
 r^p\leqslant F_p\leqslant 2^N\sigma^p .
 \label{eq:open}
\end{equation}
Identifying corresponding vertical bonds at the two ends gives $2^{-N}F_p\leqslant \Tr C_p\leqslant F_p$. To see this, use the pairing argument of Onsager described by Nagle~\cite{RN169} (see also~\cite{RN892}). At each oxygen divide the four bonds into two pairs. Each ice-ruled configuration is counted twice at each oxygen if an incoming bond is paired with an outgoing one. For a fixed pairing, the open slab consists of closed paths and $N$ paths with free ends. Each path has two orientations. Joining the ends leaves the original closed paths intact and turns the $N$ open paths into closed ones. Thus at most a factor $2^N$ is lost, and the overcounting factor $2^{2Np}$ is the same in both calculations.

The end correction to the entropy per site is thus at most $(\ln2)/(2p)$, independently of $n$. For periodic polytypes the existence of the bulk limit also follows from the convergence theorem of Bencs, Borb\'enyi and Csikv\'ari for Eulerian orientations~\cite{RN893}. Indeed, the fraction of sites having each prescribed finite neighborhood converges on increasing the three periods of the lattice. Taking the thermodynamic limit, we obtain
\begin{equation}
 S_{\Ic}\leqslant S\leqslant S_{\Ih}.
 \label{eq:sandwich}
\end{equation}
For a prescribed nonperiodic stacking the same bounds hold for the lower and upper limits. Thus cubic stacking minimizes the residual entropy. In particular, if $S_{\Ic}=S_{\Ih}$, the residual entropy is independent of the stacking sequence. Conversely, a difference between the bulk residual entropies of any two such stackings would prove $S_{\Ic}<S_{\Ih}$.

\subsection{Necessary and sufficient condition for $\lambda_{{\rm max},MA}=\lambda_{{\rm max},M}$}   \label{n-s}
Fix the number $k$ of upward arrows. Write $M_k$ and $A_k$ for the restrictions of $M$ and $A$ to this block and put $r_k=\rho(M_k)$ and $\sigma_k=\rho(M_kA_k)$. Let $v$ and $u$ be the corresponding positive unit right eigenvectors, so that
\begin{equation}
 M_kv=r_kv,\qquad M_kA_ku=\sigma_ku.
 \label{eq:uv}
\end{equation}
These eigenvalues are simple in each block, as shown in Section~\ref{central}. We now prove the equivalence
\begin{equation}
 r_k=\sigma_k\quad\Longleftrightarrow\quad A_ku=u
 \quad\Longleftrightarrow\quad A_kv=v .
 \label{eq:iff}
\end{equation}

Suppose that $r_k=\sigma_k$. Then $\|M_kv\|_2=r_k=\|M_k\|_2$, so $M_k^{T}M_kv=r_k^2v$ and $M_k^{T}v=r_kv$. Since $M_k^{T}A_kv=r_kA_kv$ as well, simplicity and normalization give $A_kv=v$. It follows that $M_kA_kv=r_kv$ and $u=v$.

Conversely, if $A_kv=v$, we have, by the symmetry of $M_kA_k$,
\begin{equation}
 r_k v^{T}u=(M_kA_kv)^{T}u=v^{T}M_kA_ku=\sigma_k v^{T}u.
 \label{eq:positive}
\end{equation}
Since $v^{T}u>0$, $r_k=\sigma_k$. If $A_ku=u$, then $M_ku=\sigma_ku$ and again $r_k=\sigma_k$. This proves equation~(\ref{eq:iff}). The condition on $v$ is the inversion criterion discussed in~\cite{RN890}. The equivalent condition on $u$ can be tested using a symmetric matrix.

For the full matrices the comparison can be stated without specifying $k$. If a nonnegative eigenvector $u$ of $MA$ corresponding to $\lA$ satisfies $Au=u$, it follows from $Mu=\lA u$ and equation~(\ref{eq:gap}) that $\lM=\lA$. Conversely, if $r=\sigma$, choose any $k$ for which $r_k=r$. Since $r_k\leqslant\sigma_k\leqslant\sigma$, equality holds throughout. Extending the corresponding $u$ in equation~(\ref{eq:uv}) by zeros gives the required eigenvector of $MA$.

The normality criterion~\cite{RN733} concerns the entire matrix. If $M$ is normal, there is a unitary matrix $T$ such that
\begin{equation}
 M=T\Lambda T^{-1},\qquad M^{\dagger}=T\overline\Lambda T^{-1},
 \qquad MM^{\dagger}=T|\Lambda|^2T^{-1},
 \label{eq:normal}
\end{equation}
where $\Lambda$ is diagonal. For any matrix $X$, we write $\overline{X}$ for its entrywise complex conjugate, $X^{T}$ for its transpose and $X^{\dagger}=(\overline{X})^{T}$ for its Hermitian adjoint. Since $M$ is real, $M^{\dagger}=M^{T}$. Normality therefore implies $\lambda_{{\rm max},MM^{T}}=\lM^2$ and $\lambda_{{\rm max},MA}=\lambda_{{\rm max},M}$. The criterion in equation~(\ref{eq:iff}) involves only a leading eigenvector; thus, equation~(\ref{eq:iff}) is a relaxed condition of the normality of $M$.

\subsection{The largest eigenvalue and the central blocks}   \label{central}
We call a block in which the largest eigenvalue is attained a leading block. For both $M$ and $MA$, we show that a leading block has equal numbers of upward and downward vertical arrows for even $N$. For odd $N$ these numbers differ by one.

Consider first a diagonal element $M_{\alpha\alpha}$. In equation~(\ref{eq:neigh}), put $x_e=a_i$ on the bond $U_iV_i$, assign 1 to all the bonds in one of the two remaining directions and 0 to all those in the other direction. Both restrictions in equation~(\ref{eq:M}) are satisfied. If $a_i=1$ and the site $V_j$ reached from $U_i$ in the direction assigned 0 has $a_j=0$, interchange the values on $U_iV_i$ and $U_iV_j$. The resulting upper configuration is obtained by moving an upward arrow from $i$ to $j$. Either of the two directions $(-1,0)$ and $(-1,1)$ can be chosen for this move.

The two steps generate the periodic array. If we disregard the directions of the moves, successive exchanges with empty neighbors connect any two arrangements of $k$ occupied positions. In each direction the number of occupied--empty pairs equals the number of empty--occupied pairs on a periodic line. Thus at each configuration the number of allowed moves out equals the number of moves in. A connected directed graph with this property is strongly connected, as can be seen by considering a strongly connected component with no incoming edge. Balance leaves it no outgoing edge either. This proves that $M_k$ is irreducible. Its diagonal elements are positive, so it is primitive. Any product in equation~(\ref{eq:product}) has this property in the same block, since a step in one factor can be accompanied by diagonal steps in all the others. In particular, $(M_kA_k)^2=M_kM_k^{T}$ is primitive, so that $M_kA_k$ is also primitive.

To compare blocks, consider a slab of $m$ monolayers with both ends free. Let $F_m(k)$ be the number of configurations having $k$ upward arrows at the lower end. Following the construction of Nagle~\cite{RN169} (pp.~9--10), we pair the four bonds at each site and count the paths which go through the slab. Denote by $\ell$ the number of closed paths and by $t$ the number of paths joining the lower end of the slab to the upper end for a given pairing $\mathcal P$. The other paths consist of $(N-t)/2$ paths joining two lower bonds and the same number joining two upper bonds. Each path returning to the lower end contributes just one upward arrow at that end, whichever way the path is directed. Thus
\begin{equation}
 F_m(k)=\sum_{\mathcal P}2^{\ell+N-t-2Nm}
 \binom{t}{k-(N-t)/2},
 \label{eq:pairs}
\end{equation}
where the binomial coefficient is zero if its lower argument is outside $[0,t]$. The factor $2^{-2Nm}$ removes the twofold counting at each site. Each term in equation~(\ref{eq:pairs}) is largest at $k=N/2$ for even $N$ and at $k=(N\pm1)/2$ for odd $N$. For $m=pq$, $F_m(k)=\one^{T}(C_p)_k^q\one$. Taking the $q$th root and letting $q\to\infty$ gives $\rho((C_p)_k)$. Hence a central block attains the largest spectral radius.

It remains to exclude the possibility that a noncentral block has the same largest eigenvalue. In a single layer select all the lower vertical bonds for even $N$ and all but one for odd $N$. Group the selected ends into pairs and connect each pair by an internal path in the honeycomb network. Retain the internal edges used an odd number of times. Together with the selected bonds they have even degree at every oxygen. Pair the bonds in this set among themselves at each oxygen and do the same for its complement. If even one layer has this pairing, at most one path can join opposite ends of the slab. This pairing therefore contributes only when $|2k-N|\leqslant 1$.

On summing equation~(\ref{eq:pairs}) over $k$, the relative weight of a pairing is $2^\ell$. Changing the pairing at one site changes $\ell$ by at most one. There are $3^{2N}$ pairings in a layer. With all other layers fixed, any two of their weights differ by a factor of at most $2^{2N}$. The conditional probability of the chosen pairing is therefore at least $6^{-2N}$. The probability that it is absent from every layer is at most $(1-6^{-2N})^m$. For a noncentral $k$ we thus have
\begin{equation}
 F_m(k)\leqslant(1-6^{-2N})^m\sum_{j=0}^N F_m(j).
 \label{eq:strict}
\end{equation}
Taking $q$th roots with $m=pq$ and passing to the limit gives
\[
 \rho((C_p)_k)\leqslant(1-6^{-2N})^p\rho(C_p)<\rho(C_p)
 \qquad (|2k-N|>1).
\]
This applies to $M$ and $MM^{T}$. Since $(M_kA_k)^2=M_kM_k^{T}$, it also identifies the leading blocks of $MA$. For even $n$ the unique leading block has $k=n^2/2$. For odd $n$ reversal of all arrows interchanges the blocks $k=(n^2-1)/2$ and $k=(n^2+1)/2$. The largest eigenvalue is then doubly degenerate in the full matrix and simple in each of these blocks. We can thus compare $M$ and $MA$ by applying equation~(\ref{eq:iff}) in a single common leading block. From now on $u$ and $v$ refer to the same choice of $k$, and we omit the suffix $k$.

We can now determine when the bounds in equation~(\ref{eq:periodic}) are strict. Suppose that $r<\sigma$ at a fixed $n$. Equality in equation~(\ref{eq:FK}) requires $z_j$ to be constant on the support of each row of $P$. The diagonal entries are positive and the block is irreducible. Thus $x$ must be proportional to $v$ for $M$, and to $Av$ for $M^{T}$. Apply equation~(\ref{eq:twoG}) around a period, starting with the positive leading eigenvector of the product in this block. Equality throughout is impossible if the two kinds of layer both occur, since a change from one to the other would require $Av=v$. The lower bound is then strict.

For the upper bound, the leading right and left singular vectors of $M$ in the block are $Au$ and $u$, respectively. They are unique up to sign, since $M^{T}M$ and $MM^{T}$ are irreducible there. If $\|M^2\|_2=\sigma^2$, the first multiplication must carry a maximizing vector into another maximizing vector. This would give $u=Au$. Hence $\|M^2\|_2<\sigma^2$, and the same holds for $(M^{T})^2$. If two consecutive layers have the same orientation, including across the end of a period, a cyclic shift brings their factors together without changing the spectral radius. The upper bound is then strict. Thus at this $n$ every periodic stacking other than the two pure types has an entropy strictly between $S_{\Ic}(n)$ and $S_{\Ih}(n)$.

\subsection{Symmetry operations and reduction of the transfer matrices}   \label{sym}

\textit{Two translations and three reflections of a monolayer.}
In discussing the symmetry of a monolayer, we should pay particular attention to the periodic boundary conditions. A reflection may change the shape of the cell used to represent a periodic monolayer. It is a symmetry only if it preserves the bonds across the boundary. We use the indices outside the circles in figure~\ref{fig:turn}(b).

In the projection of figure~\ref{fig:vertical}(b), take $\boldsymbol e_c=(1,0)$ and $\boldsymbol e_r=(1/2,\sqrt{3}/2)$. The positions of the two oxygen sites in cell $(r,c)$ are $\boldsymbol x=r\boldsymbol e_r+c\boldsymbol e_c$ and $\boldsymbol x+\boldsymbol d$, with $\boldsymbol d=(2\boldsymbol e_r-\boldsymbol e_c)/3$. A translation by one row or one column acts on both faces as $T_r(r,c)=(r+1,c)$ or $T_c(r,c)=(r,c+1)$, respectively. Figures~\ref{fig:moves}(a) and (b) show the cycles $1\to2\to3\to1$ and $3\to6\to9\to3$, respectively, with the same cycles on the primed face.

Put $b=n-1$. The three mirrors are inclined at $30^\circ$, $90^\circ$ and $150^\circ$ to the rows. We take their equations to be $y=x/\sqrt{3}$, $x=b/2$ and $x+\sqrt{3}y=b$, respectively. Reflection of $\boldsymbol x$ and $\boldsymbol x+\boldsymbol d$ gives the permutations of the lower and upper bonds, respectively. With coordinates taken modulo $n$, we obtain
\begin{equation}
 \begin{array}{c@{\qquad}ll}
  & U \text{ (lower)} & V \text{ (upper)} \\[2pt]
  30^\circ &R(r,c)=(c,r)&R'(r,c)=(c-1,r+1),\\
  90^\circ &F(r,c)=(r,b-r-c)&F'(r,c)=(r,b-r-c),\\
  150^\circ&H(r,c)=(b-r-c,c)&H'(r,c)=(b-1-r-c,c).
 \end{array}
 \label{eq:operations}
\end{equation}
The shifts on the upper face arise from the displacement $\boldsymbol d$. In fact, $R'=T_r^{-1}T_cR$, $F'=F$ and $H'=T_r^{-1}H$. The vertical arrows keep their directions.

\fig{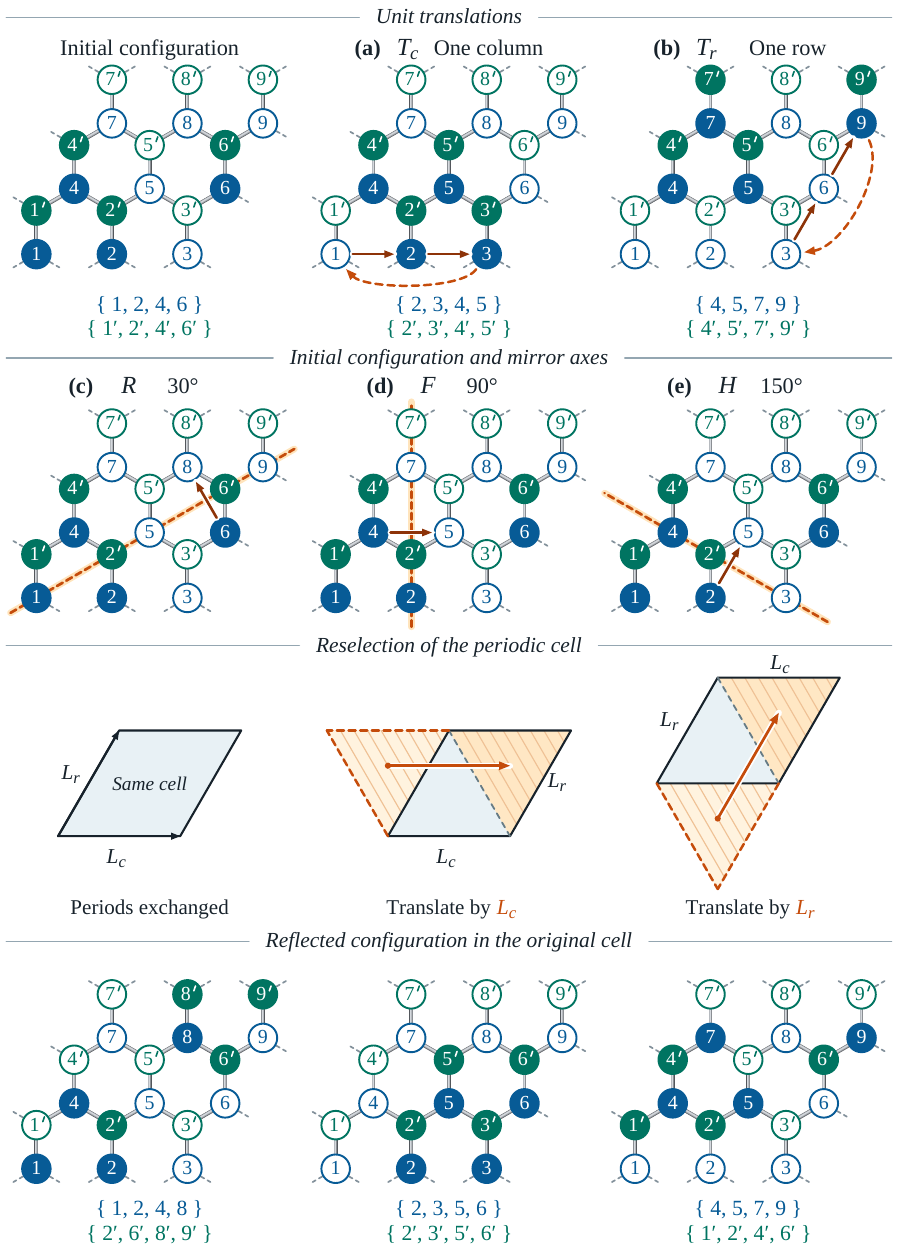}{Symmetries of a $3\times3$ monolayer. Blue and green circles denote lower and upper vertical bonds. Filled circles mark the upward arrows listed below each configuration. The top row shows the initial state and its translation by (a) one column and (b) one row. Curved arrows represent the translation across the periodic boundary. The second row shows the same initial state with the mirrors (c) $R$, (d) $F$ and (e) $H$. In the third row the solid outline marks the original cell. The arrows move the outer triangles by a full period into the hatched regions. The bottom row shows the reflected states in that cell.}

In figure~\ref{fig:moves} the three lines pass through $1,2',5,6',9$ in (c), $2,2',7,7'$ in (d) and $3,2',4$ in (e). In particular, the line in (e) makes an angle of $30^\circ$ with the short diagonal through $3,5,7$. The distinction can be checked on the bond $U_3V_3$. Reflection in (e) fixes $U_3$ and takes $V_3$ to the periodic image of $V_9$ below the bottom row. Reflection in the short diagonal would place $V_3$ between upper sites. More generally, put $q=b-r-c$. The three neighbors of $U_{r,c}$ in equation~(\ref{eq:neigh}) go under $H'$ to $(q-1,c)$, $(q,c)$ and $(q-1,c+1)$, precisely the neighbors of $U_{q,c}$. In the same list of three neighbors, $R$ interchanges the first and third bond directions and $F$ interchanges the last two.

\textit{Reselecting the periodic cell.}
For an array of $h$ rows and $w$ columns put $\boldsymbol L_r=h\boldsymbol e_r$ and $\boldsymbol L_c=w\boldsymbol e_c$. Only the linear part of a reflection acts on a period vector. The images of the two periods must generate the same lattice of translations. In the order $(\boldsymbol L_r,\boldsymbol L_c)$ the new periods and the corresponding conditions are
\[
\begin{array}{c@{\quad}ll@{\quad}l}
 R &h\boldsymbol e_c & w\boldsymbol e_r & h=w,\\
 F &\boldsymbol L_r-h\boldsymbol e_c &-\boldsymbol L_c & w\mid h,\\
 H &-\boldsymbol L_r &\boldsymbol L_c-w\boldsymbol e_r & h\mid w .
\end{array}
\]
For example, $R$ requires both $w\mid h$ and $h\mid w$. Thus the reflection from lower left to upper right is available only for equal periods. For $F$, going once through the rows changes the reflected column by $-h$, which must vanish modulo $w$. The same argument applied to $H$ exchanges the roles of $h$ and $w$. On a $4\times3$ array all three tests fail, whereas on a $6\times3$ array $F$ alone is allowed.

For $h=w=n$ the third row of figure~\ref{fig:moves} shows how to recover the initial cell. In (c) the two periods are exchanged. In (d) we can choose the reflected cell with sides $\boldsymbol L_c$ and $\boldsymbol L_r-\boldsymbol L_c$, since a period can be taken with either sign. Translating its left triangle by $\boldsymbol L_c$ restores the original parallelogram. In (e) the sides can be taken as $\boldsymbol L_r$ and $\boldsymbol L_c-\boldsymbol L_r$. The lower triangle is moved by $\boldsymbol L_r$. The choice of representatives changes, but every bond across the cut is preserved.

\textit{Symmetry classes.}
Write $G=\langle T_r,T_c,R,F\rangle$ for the group acting on the lower bond labels. The third reflection is $H=FRF$, and $FR$ and $RF$ are the two rotations through $120^\circ$ and $240^\circ$ up to translations. The resulting point group is $D_3$. Its six elements permute the three bond directions in all possible ways. For $n\geqslant2$ they are distinct modulo $n$, and each admits $n^2$ translations. Thus $|G|=6n^2$. For $n=1$ the action on the labels is trivial. The primed operations generate the same permutation group, since they differ from the unprimed ones only by translations.

Following Nagle~\cite{RN169}, we group configurations into orbits of $G$, called \textit{symmetry classes} $\mathcal C_i$, with sizes $d_i$, $i=1,\ldots,s$. Each symmetry acts by a permutation $g$ on the lower face and a permutation $g'$ on the upper face. It carries the internal arrow assignments bijectively to assignments satisfying the transformed boundary conditions. As $g'$ permutes the members of each column class, we have
\begin{equation}
 M_{g\alpha,g'\beta}=M_{\alpha\beta},\qquad
 \sum_{\beta\in\mathcal C_j}M_{g\alpha,\beta}
 =\sum_{\beta\in\mathcal C_j}M_{\alpha,\beta}.
 \label{eq:classes}
\end{equation}
The second equality follows by changing the summation variable from $\beta$ to $g'\beta$. It holds even when the two permutations in the first equality differ.

\textit{The action of $A$ on the classes.}
On the bond labels the half-turn in figure~\ref{fig:turn} gives $A(r,c)=(-1-r,-1-c)$ modulo $n$. Direct substitution in equation~(\ref{eq:operations}) gives
\begin{equation}
 AT_rA=T_r^{-1},\quad AT_cA=T_c^{-1},\quad ARA=R,\quad
 AFA=T_c^{-1}F,\quad AHA=T_r^{-1}H .
 \label{eq:conj}
\end{equation}
If $\beta=g\alpha$, then $A\beta=(AgA)A\alpha$, where $AgA$ belongs to the same group. Since $A^2=I$, the image of a class is a whole class. We may therefore write
\begin{equation}
 A\mathcal C_i=\mathcal C_{a(i)},\qquad
 a(a(i))=i,\qquad d_{a(i)}=d_i,\qquad
 (A_{\rm reduce})_{ij}=\delta_{j,a(i)} .
 \label{eq:ared}
\end{equation}
Two classes interchanged by $A$ have equal sizes. Their eigenvector components need not be equal.

\textit{Components of the leading eigenvector.} Within a central block, the leading eigenvector is constant on each class. We follow Nagle's treatment of square ice on a cylinder~\cite{RN169} (pp.~10--11, figures~5 and 6) and of hexagonal monolayers (pp.~13--14, figure~8). For $K=M$ or $MA$ in a central block, put
\begin{equation}
 f^{(l)}=K^l\one,\qquad l=0,1,\ldots .
 \label{eq:powers}
\end{equation}
Here $\one$ denotes the vector of ones. For $K=M$, $(f^{(l)})_\alpha$ counts the allowed configurations of $l$ successive monolayers of ice Ic with the configuration $\alpha$ fixed at the lower end and the upper end free.

More explicitly, suppose that $f^{(l)}_\beta=c_j^{(l)}$ for every $\beta\in\mathcal C_j$. Equation~(\ref{eq:classes}) shows that $(Mf^{(l)})_\alpha$ is constant for $\alpha\in\mathcal C_i$. Also $(Af^{(l)})_\beta=c_{a(j)}^{(l)}$ for $\beta\in\mathcal C_j$ by equation~(\ref{eq:ared}). Thus multiplication by $MA$ has the same property. Starting with $f^{(0)}=\one$, induction gives
\begin{equation}
 (K^l\one)_\alpha=(K^l\one)_{\alpha'}\quad
 \text{if }\alpha,\alpha'\in\mathcal C_i,\qquad l=0,1,\ldots .
 \label{eq:nagle}
\end{equation}
For $MA$, it suffices that $A$ permutes entire classes. Commutation of $MA$ with each translation is unnecessary.

Let $x$ and $z$ be positive right and left eigenvectors of $K$ corresponding to $\lambda=\lambda_{{\rm max},K}$. Divide equation~(\ref{eq:nagle}) by $\lambda^l$ and let $l$ tend to infinity. Since the block is primitive, the Perron--Frobenius theorem gives
\begin{equation}
 \lim_{l\to\infty}\frac{K^l\one}{\lambda^l}
       =\frac{z^{T}\one}{z^{T}x}\,x .
 \label{eq:plimit}
\end{equation}
The coefficient of $x$ is positive and independent of $\alpha$. Thus $x_\alpha=x_{\alpha'}$ whenever $\alpha,\alpha'\in\mathcal C_i$. The argument applies to both $v$ and $u$ without any assumption of symmetry of $M$.

\textit{Reduction and symmetrization.} Denote the common value of $x_\alpha$ in class $\mathcal C_i$ by $c_i$. Choose any one $\alpha\in\mathcal C_i$ and put
\begin{equation}
 (K_{\rm reduce})_{ij}=\sum_{\beta\in\mathcal C_j} K_{\alpha\beta},
 \qquad x_{\rm reduce}=(c_1,\ldots,c_s)^{T}.
 \label{eq:red}
\end{equation}
The row sum over each class is independent of the representative. Indeed, for $MA$ it is obtained simply by changing the column class in the corresponding sum for $M$,
\begin{equation}
 \begin{split}
 [(MA)_{\rm reduce}]_{ij}
 &=\sum_{\beta\in\mathcal C_j}M_{\alpha,A\beta}
   =\sum_{\gamma\in\mathcal C_{a(j)}}M_{\alpha\gamma}
   =(M_{\rm reduce})_{i,a(j)},\\
 (MA)_{\rm reduce}&=M_{\rm reduce}A_{\rm reduce}.
 \end{split}
 \label{eq:prodred}
\end{equation}
The eigenvalue equation at $\alpha$ becomes $\sum_j(K_{\rm reduce})_{ij}c_j=\lambda c_i$. Since all $c_i$ are positive, $\lambda$ is also the largest eigenvalue of $K_{\rm reduce}$. The original eigenvector is recovered by repeating $c_i$ exactly $d_i$ times at the positions of class $\mathcal C_i$.

The reduction preserves the leading eigenvector in each block. It excludes eigenvectors whose components vary within a class.

For $n=2$ and $k=2$ write $ij$ for a configuration with upward arrows at $i$ and $j$. Translations and $R$ give two classes, $\{14,23\}$ and $\{12,13,24,34\}$. Reflection $F$ takes $14$ to $24$ and joins the classes. All six configurations now belong to a single class as in Nagle~\cite{RN169} (p.~14), and $M_{\rm reduce}=(MA)_{\rm reduce}=(36)$. On the other hand, denoting the unit vector at $ij$ by $e_{ij}$, we find from equation~(\ref{eq:M}) that $M(e_{12}-e_{34})=-4(e_{12}-e_{34})$. A translation interchanges $12$ and $34$, so this eigenvector is lost in the reduction.

The symmetry of $MA$ need not be apparent in $B=(MA)_{\rm reduce}$, since the classes may differ in size. Summing over the pairs of configurations in $\mathcal C_i$ and $\mathcal C_j$ gives
\begin{equation}
 d_iB_{ij}=\sum_{\alpha\in\mathcal C_i}\sum_{\beta\in\mathcal C_j}
 (MA)_{\alpha\beta}=d_j B_{ji}.
 \label{eq:weights}
\end{equation}
For a unit vector $x$ we have $\sum_i d_i c_i^2=1$. The components in the orthonormal class basis are therefore $\widetilde c_i=\sqrt{d_i}\,c_i$, and the matrix in this basis is
\begin{equation}
 (\widehat{K})_{\rm reduce}
    =D^{1/2}K_{\rm reduce}D^{-1/2},\qquad
 D={\rm diag}(d_1,\ldots,d_s).
 \label{eq:orth}
\end{equation}
This similarity transformation preserves the eigenvalues. For $K=MA$, equation~(\ref{eq:weights}) gives
\begin{equation}
 [(\widehat{MA})_{\rm reduce}]_{ij}
 =\sqrt{\frac{d_i}{d_j}}\,B_{ij}
 =\sqrt{\frac{d_j}{d_i}}\,B_{ji}
 =[(\widehat{MA})_{\rm reduce}]_{ji}.
 \label{eq:symmetrised}
\end{equation}

For $n=3$ and $k=4$ the 126 configurations form five classes. Denote a configuration by the four positions of its upward arrows. The representatives, sizes and action of $A$ are
\[
\begin{array}{c|rrrrr}
i&1&2&3&4&5\\ \hline
\text{Representative}&1234&6789&1246&1256&1259\\
d_i&27&27&27&27&18\\
a(i)&2&1&3&4&5
\end{array} .
\]
All the configurations on either face in figure~\ref{fig:moves} belong to $\mathcal C_3$. The two reduced matrices are
\begin{equation}
\setlength{\arraycolsep}{2.5pt}
 M_{\rm reduce}=\begin{pmatrix}
362&392&362&406&284\\389&362&389&406&296\\389&362&389&406&296\\
406&406&406&446&322\\444&426&444&483&360
\end{pmatrix},\quad
 (MA)_{\rm reduce}=\begin{pmatrix}
392&362&362&406&284\\362&389&389&406&296\\362&389&389&406&296\\
406&406&406&446&322\\426&444&444&483&360
\end{pmatrix}.
\label{eq:three}
\end{equation}
The $A$-permutation interchanges the first two columns. In the second matrix the entries at $(1,5)$ and $(5,1)$ satisfy $27\times284=18\times426$. Both become $142\sqrt{6}$ in $(\widehat{MA})_{\rm reduce}$.

Finally, by equation~(\ref{eq:ared}), $(A_{\rm reduce})_{ij}$ can be non-zero only if $d_i=d_j$. Hence $A_{\rm reduce}$ commutes with both $D^{1/2}$ and $D^{-1/2}$. Equations~(\ref{eq:prodred}) and (\ref{eq:orth}) then give
\begin{equation}
 \begin{split}
 (\widehat{MA})_{\rm reduce}
 &=D^{1/2}M_{\rm reduce}A_{\rm reduce}D^{-1/2}\\
 &=D^{1/2}M_{\rm reduce}D^{-1/2}A_{\rm reduce}
 =(\widehat{M})_{\rm reduce}A_{\rm reduce}.
 \end{split}
 \label{eq:finalred}
\end{equation}

The order of the reduced block is the number of symmetry classes. If the cycles of $g\in G$ have lengths $\ell_j(g)$, a configuration fixed by $g$ has the same arrow direction throughout each cycle. By Burnside's lemma the number of classes with $k$ upward arrows is therefore
\[
 s=\frac{1}{|G|}\sum_{g\in G}[z^k]\prod_j\bigl(1+z^{\ell_j(g)}\bigr),
\]
where $[z^k]$ denotes the coefficient of $z^k$. Table~\ref{tab:size} gives the orders for a central block. Even after symmetry reduction, the order increases from $35\,070$ for $n=5$ to $42\,032\,460$ for $n=6$ and $214\,985\,607\,668$ for $n=7$.

\begin{table}[htbp]\centering
\caption{Orders of the transfer matrices for an $n\times n$ monolayer. The last two columns refer to the central block with $k=\lfloor n^2/2\rfloor$ before and after reduction by the spatial symmetries.}
\label{tab:size}
\vspace{4pt}
\begin{tabular*}{.93\linewidth}{@{\extracolsep{\fill}}rrrr@{}}
\toprule
$n$ & Full matrix $2^{n^2}$ & Central block $\binom{n^2}{k}$ & Reduced block\\
\midrule
1&2&1&1\\
2&16&6&1\\
3&512&126&5\\
4&65\,536&12\,870&157\\
5&33\,554\,432&5\,200\,300&35\,070\\
6&68\,719\,476\,736&9\,075\,135\,300&42\,032\,460\\
\bottomrule
\end{tabular*}
\end{table}

\section{Numerical results for $n=1,\ldots,5$}   \label{numer}
Table~\ref{tab:values} gives the largest eigenvalues and the residual entropies for infinitely many layers. For $n=1$, the three internal bonds join the same pair of sites and $M=3I$. For $n=2$, the six configurations in the central block form a single symmetry class with row sum 36.

\begin{table}[H]\centering
\caption{Largest eigenvalues and residual entropies per site. The values of $\Delta_n$ were calculated before rounding.}
\label{tab:values}
\vspace{4pt}\begin{tabular*}{\linewidth}{@{\extracolsep{\fill}}rrrrrr@{}}
\toprule
$n$&$\lM$&$\lA$&$S_{\Ic}(n)$&$S_{\Ih}(n)$&$\Delta_n$\\
\midrule
1&3&3&0.5493061443&0.5493061443&0\\
2&36&36&0.4479398673&0.4479398673&0\\
3&1\,917.523895&1\,917.674107&0.4199327775&0.4199371293&$4.351855\times10^{-6}$\\
4&590\,412.152395&590\,418.325127&0.4152680042&0.4152683309&$3.267156\times10^{-7}$\\
5&912\,890\,267.989&912\,948\,713.535&0.4126425249&0.4126438053&$1.280410\times10^{-6}$\\
\bottomrule
\end{tabular*}
\end{table}

Section~\ref{n-s} gives a necessary and sufficient condition for $r=\sigma$, namely $Av=v$ or, equivalently, $Au=u$. This condition holds for $n=1,2$ and fails for $n=3,4,5$. For the latter three sizes we verified $r<\sigma$ using the Collatz--Wielandt bounds
\begin{equation}
 \min_i\frac{(Kx)_i}{x_i}\leqslant\rho(K)\leqslant
 \max_i\frac{(Kx)_i}{x_i}
 \label{eq:CW}
\end{equation}
for each reduced matrix $K$ and a positive integer vector $x$. We retained all configurations in the central block and summed over the internal bonds row by row for $n=5$. The relative width of each interval is below $3\times10^{-14}$. In each case the upper bound on $r$ lies below the lower bound on $\sigma$, which also rules out normality of $M$.

Both entropies decrease with $n$ over the range in table~\ref{tab:values}. Their difference $\Delta_n$ falls by a factor of about 13 from $n=3$ to 4, then increases nearly fourfold from $n=4$ to 5.

For $n=3$, $A$ interchanges the first two classes in equation~(\ref{eq:three}). For the configuration $\alpha$ with upward arrows at $1,2,3,4$, we obtain $v_\alpha=0.0840290118$ and $v_{A\alpha}=0.0857070657$. For all three sizes with $r<\sigma$, $v$ is much closer to $u$ than to $Av$ (table~\ref{tab:vec}).

\begin{table}[H]\centering
\caption{Distances between unit eigenvectors in one central block, with each symmetry class weighted by its multiplicity. The last column gives the lower bound in equation~(\ref{eq:B}).}
\label{tab:vec}
\vspace{4pt}\begin{tabular*}{\linewidth}{@{\extracolsep{\fill}}rrrrrr@{}}
\toprule
$n$&$\|Av-v\|_2$&$\|Au-u\|_2$&$\|u-v\|_2$&$\|u-Av\|_2$&$B_n$\\
\midrule
1, 2&0&0&0&0&0\\
3&0.01233113&0.01270449&0.000221644&0.01251838&$4.350491\times10^{-6}$\\
4&0.00456965&0.00457578&0.000012107&0.00457273&$3.267133\times10^{-7}$\\
5&0.01125888&0.01137401&0.000156706&0.01131642&$1.280164\times10^{-6}$\\
\bottomrule
\end{tabular*}
\end{table}

We can bound $\Delta_n$ from below using $v$ alone. Since $v^{T}M^{T}v=r$ and $\|M^{T}v\|_2\leqslant\sigma$, equation~(\ref{eq:gap}) gives
\begin{equation}
 \Delta_n\geqslant B_n=\frac{1}{4n^2}
       \ln\left(1+\left\|\frac{M^{T}v}{r}-v\right\|_2^2\right).
 \label{eq:B}
\end{equation}
For even $n$ this is Matsumoto's R\'enyi bound of order two~\cite{RN890}. The same argument applies to either central block for odd $n$. The bound accounts for more than $99.96\%$ of $\Delta_n$ for each of the three sizes.

It follows from Section~\ref{central} that for $n=3,4,5$ every other periodic stacking has a residual entropy strictly between those of ice Ic and ice Ih. Each period in table~\ref{tab:periods} contains four layers of each orientation. The three entropies differ because the layers occur in different orders.

\begin{table}[H]\centering
\caption{Residual entropy per site for three periodic stackings at $n=3$.}
\label{tab:periods}
\vspace{4pt}\begin{tabular*}{.80\linewidth}{@{\extracolsep{\fill}}lr@{}}
\toprule
Stacking sequence & $S(3\,|\,C_8)$\\
\midrule
\stackseq{M\;M\;M\;M\;M^{T}\;M^{T}\;M^{T}\;M^{T}} & 0.4199338335\\
\stackseq{M\;M\;M^{T}\;M^{T}\;M\;M\;M^{T}\;M^{T}} & 0.4199348889\\
\stackseq{M\;M^{T}\;M\;M^{T}\;M^{T}\;M\;M^{T}\;M} & 0.4199360084\\
\bottomrule
\end{tabular*}
\end{table}

\section{Discussion and Summary}   \label{discuss}
The distances $\|u-v\|_2$ and $\|u-Av\|_2$ in table~\ref{tab:vec} determine the entropy difference. The symmetry of $MA$ gives
\begin{equation}
 \sigma u^{T}Av=u^{T}(MA)Av=u^{T}Mv=r u^{T}v .
 \label{eq:uvA}
\end{equation}
Since $u$, $v$ and $Av$ are unit vectors, we have
\begin{equation}
 \Delta_n=\frac{1}{2n^2}\ln\frac{u^{T}v}{u^{T}Av}
 =\frac{1}{2n^2}\ln
 \frac{1-\frac12\|u-v\|_2^2}{1-\frac12\|u-Av\|_2^2}.
 \label{eq:overlap}
\end{equation}
For $n=5$, $u^{T}v=0.9999999877$ and $u^{T}Av=0.9999359693$. The deviation of the second overlap from unity is about 5200 times that of the first. It accounts for nearly all of the entropy difference at this size.

A complementary bound follows from the eigenvectors of $M$. Suppose that $M$ is diagonalizable in the central block and write $MT=T\Lambda$, with the eigenvectors as columns of $T$. Since $M^{T}A=AM$,
\begin{equation}
 (T^{T}AT)\Lambda=\Lambda(T^{T}AT).
 \label{eq:TAT}
\end{equation}
Hence $(T^{T}AT)_{ij}=0$ whenever $\lambda_i\ne\lambda_j$. Writing $u=Tc$ and $Au=Tb$, we obtain
\begin{equation}
 \sigma c_j=\lambda_j b_j,\qquad
 (T^{T}AT)c=(T^{T}T)b .
 \label{eq:expansion}
\end{equation}
The Gram matrix $T^{\dagger}T$ need not have the block structure of $T^{T}AT$. With the columns of $T$ normalized, the inequality $\|M\|_2\leqslant\|T\|_2\|\Lambda\|_2\|T^{-1}\|_2$ gives
\begin{equation}
 0\leqslant\Delta_n\leqslant\frac{1}{2n^2}\ln\big(\|T\|_2\|T^{-1}\|_2\big).
 \label{eq:kappa}
\end{equation}
Thus $\ln(\|T\|_2\|T^{-1}\|_2)=o(n^2)$ would imply equal bulk entropies. Equation~(\ref{eq:TAT}) alone gives no such control over the condition number of $T$.

If $S_{\Ih}-S_{\Ic}=\delta>0$, then for each $1<\varepsilon<\exp(\delta)$ and all sufficiently large $n$ there is a real vector $y\ne0$ such that
\begin{equation}
 \frac{y^{T}MAy}{y^{T}y}\geqslant
 \varepsilon^{\,2n^2}\lM .
 \label{eq:rayleigh}
\end{equation}
Indeed, the maximum on the left is $\lA$. Conversely, if this holds for a fixed $\varepsilon>1$ and all sufficiently large $n$, then $\delta\geqslant\ln\varepsilon$ and $(u^{T}Av)/(u^{T}v)\leqslant\varepsilon^{-2n^2}$. A lower bound $u^{T}Av\geqslant\exp[-o(n^2)]$ would force $\delta=0$.

For the square ice, the transfer matrix acts on a single row of bonds, and Lieb obtained its largest eigenvalue by the Bethe ansatz~\cite{RN40,RN39}. Here each index of $M$ specifies a two-dimensional array of vertical bonds. We have yet to find a Bethe ansatz for this geometry.

In summary, the identity $M^{T}=AMA$ allows us to compare ice Ic and ice Ih using the monolayer transfer matrices $M$ and $MA$. Cubic and hexagonal stacking give the minimum and maximum residual entropies, respectively, among the ice-I polytypes considered. For $n=1,2$ all periodic stackings have the same residual entropy. For $n=3,4,5$ we find $S_{\Ic}(n)<S_{\Ih}(n)$, with every other periodic stacking strictly between these limits. The nonmonotonic variation of $\Delta_n$ makes extrapolation from these sizes unreliable. A natural next step is to determine how the overlaps in equation~(\ref{eq:overlap}) vary with layer size for larger $n$.

While preparing this manuscript, we became aware of a preprint~\cite{RN896} reporting a proof that $S_{\Ic}<S_{\Ih}$ in the thermodynamic limit. If the proof is correct, two conclusions follow. First, the ratio of the two overlaps decays exponentially with the layer size. From equation~(\ref{eq:overlap}) we obtain
\begin{equation}
 \frac{u^{T}Av}{u^{T}v}=\exp\!\left[-2n^2\delta+o(n^2)\right],
 \qquad \delta=S_{\Ih}-S_{\Ic}>0 .
 \label{eq:bulkoverlap}
\end{equation}
Second, a mixed periodic stacking must differ in residual entropy from at least one of the two pure ice systems. Consider the stacking with period \stackseq{M\;M\;M^{T}\;M^{T}} and bulk entropy $S$. By equation~(\ref{eq:sandwich}), the two differences $S-S_{\Ic}$ and $S_{\Ih}-S$ are nonnegative. They sum to $\delta$, so at least one is no smaller than $\delta/2$. Hence $S>S_{\Ic}$ or $S<S_{\Ih}$, with the possibility that both inequalities hold.

~

\funding{This work was supported by National Natural Science Foundation of China (Grants No. 12605080 and No. 12474489), Guangdong Provincial Quantum Science Strategic Initiative (Grant No. GDZX2403001), Shenzhen Fundamental Research Program (Grant No. JCYJ20240813153139050), and Research Funding for Outbound Postdoctoral Fellows in Shenzhen (Grant No. SZRCXM2401006).}

\roles{Conceptualization, D.-Z.L.; methodology, D.-Z.L.; validation, D.-Z.L., T.-Y.L.~and X.W.; formal analysis, D.-Z.L.~and T.-Y.L.; investigation, D.-Z.L.~and T.-Y.L.; resources, D.-Z.L.; software, D.-Z.L.; data curation, D.-Z.L.; visualization, D.-Z.L.; writing--original draft, D.-Z.L.~and T.-Y.L.; writing--review and editing, X.W.; supervision, X.W.; project administration, X.W.; funding acquisition, X.W.~and D.-Z.L..}

\data{The data that support the findings of this study are available upon reasonable request.}

\section*{Use of artificial intelligence}
The authors used ChatGPT (OpenAI) to assist with derivations, numerical programming and testing, data analysis, figure preparation, and the drafting of the manuscript. The authors take responsibility for the content of this paper.

~

\begingroup
\urlstyle{same}
\small
\makeatletter
\renewcommand{\@openbib@code}{%
  \setlength{\itemsep}{2.6pt}%
  \setlength{\parsep}{0pt}}
\makeatother
\bibliographystyle{iopart-num}
\bibliography{refs.bib}

@article{RN893,
   author = {Bencs, Ferenc and Borbényi, Márton and Csikvári, Péter},
   title = {{Number of Eulerian orientations for Benjamini--Schramm convergent graph sequences}},
   journal = {arXiv preprint arXiv:2409.18012},
   DOI = {10.48550/arXiv.2409.18012},
   year = {2024},
   type = {Journal Article}
}

@article{RN94,
   author = {Berg, Bernd A. and Muguruma, Chizuru and Okamoto, Yuko},
   title = {{Residual entropy of ordinary ice from multicanonical simulations}},
   journal = {Phys. Rev. B},
   volume = {75},
   number = {9},
   pages = {092202},
   DOI = {10.1103/PhysRevB.75.092202},
   url = {https://link.aps.org/doi/10.1103/PhysRevB.75.092202},
   year = {2007},
   type = {Journal Article}
}

@article{RN95,
   author = {Berg, Bernd A. and Muguruma, Chizuru and Okamoto, Yuko},
   title = {{Residual entropy of ordinary ice calculated from multicanonical Monte Carlo simulations}},
   journal = {Mol. Simul.},
   volume = {38},
   number = {11},
   pages = {856-860},
   ISSN = {0892-7022},
   DOI = {10.1080/08927022.2011.651140},
   url = {https://doi.org/10.1080/08927022.2011.651140},
   year = {2012},
   type = {Journal Article}
}

@article{RN41,
   author = {Bernal, J. D. and Fowler, R. H.},
   title = {{A Theory of Water and Ionic Solution, with Particular Reference to Hydrogen and Hydroxyl Ions}},
   journal = {J. Chem. Phys.},
   volume = {1},
   number = {8},
   pages = {515-548},
   DOI = {10.1063/1.1749327},
   url = {https://aip.scitation.org/doi/abs/10.1063/1.1749327},
   year = {1933},
   type = {Journal Article}
}

@article{RN91,
   author = {Bragg, Sir W. H.},
   title = {{The Crystal Structure of Ice}},
   journal = {Proc. Phys. Soc. London},
   volume = {34},
   number = {1},
   pages = {98-103},
   ISSN = {1478-7814},
   DOI = {10.1088/1478-7814/34/1/322},
   url = {10.1088/1478-7814/34/1/322},
   year = {1921},
   type = {Journal Article}
}

@article{RN896,
   author = {Chen, Hanshen},
   title = {{Strict separation of proton configurational entropies in cubic and hexagonal ice}},
   journal = {ChemRxiv preprint},
   DOI = {10.26434/chemrxiv.15014220/v1},
   url = {https://chemrxiv.org/doi/abs/10.26434/chemrxiv.15014220/v1},
   year = {2026},
   type = {Journal Article}
}

@article{RN883,
   author = {Chen, Zhengyue and Ran, Sheng},
   title = {{Hexagonal Stacking Maximizes Proton Configurational Entropy among Ice-I Polytypes}},
   journal = {arXiv preprint arXiv:2608.07613},
   DOI = {10.48550/arXiv.2608.07613},
   year = {2026},
   type = {Journal Article}
}

@article{RN48,
   author = {DiMarzio, E. A. and F. H. Stillinger, Jr.},
   title = {{Residual Entropy of Ice}},
   journal = {J. Chem. Phys.},
   volume = {40},
   number = {6},
   pages = {1577-1581},
   DOI = {10.1063/1.1725363},
   url = {https://aip.scitation.org/doi/abs/10.1063/1.1725363},
   year = {1964},
   type = {Journal Article}
}

@article{RN102,
   author = {Ferreyra, M. V. and Grigera, S. A.},
   title = {{Boundary conditions and the residual entropy of ice systems}},
   journal = {Phys. Rev. E},
   volume = {98},
   number = {4},
   pages = {042146},
   DOI = {10.1103/PhysRevE.98.042146},
   url = {https://link.aps.org/doi/10.1103/PhysRevE.98.042146},
   year = {2018},
   type = {Journal Article}
}

@article{RN891,
   author = {Friedland, S. and Karlin, S.},
   title = {{Some inequalities for the spectral radius of non-negative matrices and applications}},
   journal = {Duke Math. J.},
   volume = {42},
   number = {3},
   pages = {459-490},
   DOI = {10.1215/S0012-7094-75-04244-1},
   url = {https://doi.org/10.1215/S0012-7094-75-04244-1},
   year = {1975},
   type = {Journal Article}
}

@article{RN43,
   author = {Giauque, W. F. and Ashley, Muriel F.},
   title = {{Molecular Rotation in Ice at 10°K. Free Energy of Formation and Entropy of Water}},
   journal = {Phys. Rev.},
   volume = {43},
   number = {1},
   pages = {81-82},
   DOI = {10.1103/PhysRev.43.81.2},
   url = {https://link.aps.org/doi/10.1103/PhysRev.43.81.2},
   year = {1933},
   type = {Journal Article}
}

@article{RN47,
   author = {Giauque, W. F. and Stout, J. W.},
   title = {{The Entropy of Water and the Third Law of Thermodynamics. The Heat Capacity of Ice from 15 to 273°K}},
   journal = {J. Am. Chem. Soc.},
   volume = {58},
   number = {7},
   pages = {1144-1150},
   ISSN = {0002-7863},
   DOI = {10.1021/ja01298a023},
   url = {https://doi.org/10.1021/ja01298a023},
   year = {1936},
   type = {Journal Article}
}

@article{RN110,
   author = {Gohlke, Matthias and Moessner, Roderich and Pollmann, Frank},
   title = {{Polarization plateaus in hexagonal water ice Ih}},
   journal = {Phys. Rev. B},
   volume = {100},
   number = {1},
   pages = {014206},
   DOI = {10.1103/PhysRevB.100.014206},
   url = {https://link.aps.org/doi/10.1103/PhysRevB.100.014206},
   year = {2019},
   type = {Journal Article}
}

@article{RN101,
   author = {Hayashi, Takuya and Muguruma, Chizuru and Okamoto, Yuko},
   title = {{Calculation of the residual entropy of Ice Ih by Monte Carlo simulation with the combination of the replica-exchange Wang-Landau algorithm and multicanonical replica-exchange method}},
   journal = {J. Chem. Phys.},
   volume = {154},
   number = {4},
   pages = {044503},
   ISSN = {0021-9606},
   DOI = {10.1063/5.0038157},
   url = {https://doi.org/10.1063/5.0038157},
   year = {2021},
   type = {Journal Article}
}

@article{RN96,
   author = {Herrero, Carlos P. and Ramírez, Rafael},
   title = {{Configurational entropy of ice from thermodynamic integration}},
   journal = {Chem. Phys. Lett.},
   volume = {568-569},
   pages = {70-74},
   ISSN = {0009-2614},
   DOI = {10.1016/j.cplett.2013.03.010},
   url = {https://www.sciencedirect.com/science/article/pii/S0009261413003230},
   year = {2013},
   type = {Journal Article}
}

@article{RN97,
   author = {Herrero, Carlos P. and Ramírez, Rafael},
   title = {{Configurational entropy of hydrogen-disordered ice polymorphs}},
   journal = {J. Chem. Phys.},
   volume = {140},
   number = {23},
   pages = {234502},
   ISSN = {0021-9606},
   DOI = {10.1063/1.4882650},
   url = {https://doi.org/10.1063/1.4882650},
   year = {2014},
   type = {Journal Article}
}

@article{RN182,
   author = {Jisoon, Ihm},
   title = {{Residual entropy of ice: a manifestation of the fractional exclusion statistics in real three-dimensional space}},
   journal = {J. Phys. A: Math. Gen.},
   volume = {29},
   number = {1},
   pages = {L1},
   ISSN = {0305-4470},
   DOI = {10.1088/0305-4470/29/1/001},
   url = {https://dx.doi.org/10.1088/0305-4470/29/1/001},
   year = {1996},
   type = {Journal Article}
}

@article{RN113,
   author = {Kirov, Mikhail V.},
   title = {{New Two-Dimensional Ice Models}},
   journal = {J. Stat. Phys.},
   volume = {149},
   number = {5},
   pages = {865-877},
   ISSN = {1572-9613},
   DOI = {10.1007/s10955-012-0632-5},
   url = {https://doi.org/10.1007/s10955-012-0632-5},
   year = {2012},
   type = {Journal Article}
}

@article{RN112,
   author = {Kirov, Mikhail V.},
   title = {{Residual entropy of ice nanotubes and ice layers}},
   journal = {Physica A},
   volume = {392},
   number = {4},
   pages = {680-688},
   ISSN = {0378-4371},
   DOI = {10.1016/j.physa.2012.10.041},
   url = {https://www.sciencedirect.com/science/article/pii/S0378437112009557},
   year = {2013},
   type = {Journal Article}
}

@article{RN98,
   author = {Kolafa, Jiří},
   title = {{Residual entropy of ices and clathrates from Monte Carlo simulation}},
   journal = {J. Chem. Phys.},
   volume = {140},
   number = {20},
   pages = {204507},
   ISSN = {0021-9606},
   DOI = {10.1063/1.4879061},
   url = {https://doi.org/10.1063/1.4879061},
   year = {2014},
   type = {Journal Article}
}

@article{RN850,
   author = {Li, De-Zhang and Cen, Yu-Jie and Wang, Xin and Yang, Xiao-Bao},
   title = {{Residual entropy of ice: A study based on transfer matrices}},
   journal = {Phys. Rev. B},
   volume = {110},
   number = {19},
   pages = {195414},
   DOI = {10.1103/PhysRevB.110.195414},
   url = {https://link.aps.org/doi/10.1103/PhysRevB.110.195414},
   year = {2024},
   type = {Journal Article}
}

@article{RN225,
   author = {Li, De-Zhang and Huang, Wei-Jie and Yao, Yao and Yang, Xiao-Bao},
   title = {{Exact results for the residual entropy of ice hexagonal monolayer}},
   journal = {Phys. Rev. E},
   volume = {107},
   number = {5},
   pages = {054121},
   DOI = {10.1103/PhysRevE.107.054121},
   url = {https://link.aps.org/doi/10.1103/PhysRevE.107.054121},
   year = {2023},
   type = {Journal Article}
}

@article{RN170,
   author = {Li, De-Zhang and Zhao, Yu-Jun and Yang, Xiao-Bao},
   title = {{Residual entropy of ice Ih by Wang–Landau Monte Carlo simulation of an effective Ising model}},
   journal = {J. Stat. Mech.},
   volume = {2022},
   number = {10},
   pages = {103203},
   ISSN = {1742-5468},
   DOI = {10.1088/1742-5468/ac9470},
   url = {http://dx.doi.org/10.1088/1742-5468/ac9470},
   year = {2022},
   type = {Journal Article}
}

@article{RN40,
   author = {Lieb, Elliott H.},
   title = {{Exact Solution of the Problem of the Entropy of Two-Dimensional Ice}},
   journal = {Phys. Rev. Lett.},
   volume = {18},
   number = {17},
   pages = {692-694},
   DOI = {10.1103/PhysRevLett.18.692},
   url = {https://link.aps.org/doi/10.1103/PhysRevLett.18.692},
   year = {1967},
   type = {Journal Article}
}

@article{RN39,
   author = {Lieb, Elliott H.},
   title = {{Residual Entropy of Square Ice}},
   journal = {Phys. Rev.},
   volume = {162},
   number = {1},
   pages = {162-172},
   DOI = {10.1103/PhysRev.162.162},
   url = {https://link.aps.org/doi/10.1103/PhysRev.162.162},
   year = {1967},
   type = {Journal Article}
}

@article{RN155,
   author = {Lin, Keh Ying and Ma, Wen Jong},
   title = {{Residual entropy of two-dimensional ice on a ruby lattice}},
   journal = {J. Phys. A: Math. Gen.},
   volume = {16},
   number = {11},
   pages = {2515-2519},
   ISSN = {0305-4470
1361-6447},
   DOI = {10.1088/0305-4470/16/11/021},
   url = {http://dx.doi.org/10.1088/0305-4470/16/11/021},
   year = {1983},
   type = {Journal Article}
}

@article{RN154,
   author = {Lin, K. Y. and Tang, D. L.},
   title = {{Residual entropy of two-dimensional ice on a Kagome lattice}},
   journal = {J. Phys. A: Math. Gen.},
   volume = {9},
   number = {7},
   pages = {1101-1107},
   ISSN = {0305-4470
1361-6447},
   DOI = {10.1088/0305-4470/9/7/013},
   url = {http://dx.doi.org/10.1088/0305-4470/9/7/013},
   year = {1976},
   type = {Journal Article}
}

@article{RN187,
   author = {Lokotosh, T. V. and Gorun, O. M.},
   title = {{On the nature of the contributions to the entropy of Pauling ice}},
   journal = {Low Temperature Physics},
   volume = {29},
   number = {2},
   pages = {130-137},
   ISSN = {1063-777X},
   DOI = {10.1063/1.1542412},
   url = {https://doi.org/10.1063/1.1542412},
   year = {2003},
   type = {Journal Article}
}

@article{RN890,
   author = {Matsumoto, Masakazu},
   title = {{Evidence for Strictly Higher Residual Entropy in Hexagonal than Cubic Ice and Certified Deterministic Bounds}},
   journal = {ChemRxiv preprint},
   DOI = {10.26434/chemrxiv.15013629/v2},
   url = {https://chemrxiv.org/doi/abs/10.26434/chemrxiv.15013629/v3},
   year = {2026},
   type = {Journal Article}
}

@phdthesis{RN169,
   author = {Nagle, John Frederick},
   title = {{Lattice statistics of hydrogen bonded crystals. Part one. The residual entropy of ice. Part two. Hydrogen bonded ferroelectric and antiferroelectric models}},
   school = {Yale University},
   year = {1965}
}

@article{RN46,
   author = {Nagle, J. F.},
   title = {{Lattice Statistics of Hydrogen Bonded Crystals. I. The Residual Entropy of Ice}},
   journal = {J. Math. Phys.},
   volume = {7},
   number = {8},
   pages = {1484-1491},
   DOI = {10.1063/1.1705058},
   url = {https://aip.scitation.org/doi/abs/10.1063/1.1705058},
   year = {1966},
   type = {Journal Article}
}

@inbook{RN108,
   author = {Nagle, J. F.},
   title = {{Ferroelectric Models}},
   booktitle = {Phase Transitions and Critical Phenomena. Vol. 3: Series Expansions for Lattice Models},
   publisher = {Academic Press},
   address = {London},
   year = {1974},
   type = {Book Section}
}

@article{RN44,
   author = {Onsager, L and Dupuis, M},
   title = {{The electrical properties of ice}},
   journal = {Rend. Scuola Intern. Fis. `E. Fermi'},
   volume = {10},
   pages = {294-315},
   year = {1960},
   type = {Journal Article}
}

@article{RN42,
   author = {Pauling, Linus},
   title = {{The Structure and Entropy of Ice and of Other Crystals with Some Randomness of Atomic Arrangement}},
   journal = {J. Am. Chem. Soc.},
   volume = {57},
   number = {12},
   pages = {2680-2684},
   ISSN = {0002-7863},
   DOI = {10.1021/ja01315a102},
   url = {https://doi.org/10.1021/ja01315a102},
   year = {1935},
   type = {Journal Article}
}

@book{RN242,
   author = {Petrenko, Victor F. and Whitworth, Robert W.},
   title = {{Physics of Ice}},
   publisher = {Oxford University Press},
   address = {New York},
   ISBN = {9780198518945},
   DOI = {10.1093/acprof:oso/9780198518945.001.0001},
   url = {https://doi.org/10.1093/acprof:oso/9780198518945.001.0001},
   year = {2002},
   type = {Book}
}

@article{RN892,
   author = {Shtengel, Kirill and Chayes, L. P.},
   title = {{Vertex models and random labyrinths: phase diagrams for ice-type vertex models}},
   journal = {J. Stat. Mech.},
   volume = {2005},
   number = {07},
   pages = {P07006},
   ISSN = {1742-5468},
   DOI = {10.1088/1742-5468/2005/07/P07006},
   url = {https://doi.org/10.1088/1742-5468/2005/07/P07006},
   year = {2005},
   type = {Journal Article}
}

@article{RN235,
   author = {Takahasi, Hidetosi},
   title = {{Zur Slaterschen Theorie der Umwandlung von KH2PO4 (Teil 1)}},
   journal = {Proc. Phys. Math. Soc. (Japan)},
   volume = {23},
   pages = {1069-1079},
   ISSN = {0370-1239},
   DOI = {10.11429/ppmsj1919.23.0_1069},
   year = {1941},
   type = {Journal Article}
}

@article{RN103,
   author = {Vanderstraeten, Laurens and Vanhecke, Bram and Verstraete, Frank},
   title = {{Residual entropies for three-dimensional frustrated spin systems with tensor networks}},
   journal = {Phys. Rev. E},
   volume = {98},
   number = {4},
   pages = {042145},
   DOI = {10.1103/PhysRevE.98.042145},
   url = {https://link.aps.org/doi/10.1103/PhysRevE.98.042145},
   year = {2018},
   type = {Journal Article}
}

@article{RN238,
   author = {Wollan, E. O. and Davidson, W. L. and Shull, C. G.},
   title = {{Neutron Diffraction Study of the Structure of Ice}},
   journal = {Phys. Rev.},
   volume = {75},
   number = {9},
   pages = {1348-1352},
   DOI = {10.1103/PhysRev.75.1348},
   url = {https://link.aps.org/doi/10.1103/PhysRev.75.1348},
   year = {1949},
   type = {Journal Article}
}

@article{RN733,
   author = {Xu, Xia-Ze and Lin, Tong-Yu and Zhang, Guang-Ming},
   title = {{Equivalence of residual entropy of hexagonal and cubic ices from tensor network methods}},
   journal = {Phys. Rev. B},
   volume = {113},
   number = {21},
   pages = {214416},
   DOI = {10.1103/3myh-6pdf},
   url = {https://link.aps.org/doi/10.1103/3myh-6pdf},
   year = {2026},
   type = {Journal Article}
}
\endgroup

\end{document}